\documentclass[a4paper, 10pt, twocolumn]{article} 
\usepackage[british]{babel}
\usepackage{microtype}
\usepackage{amsmath,amsfonts,amsthm}
\usepackage[svgnames,table]{xcolor}
\definecolor{GammaDarkGreen}{rgb}{0.113,0.278,0.2745}
\definecolor{GammaCharcoal}{rgb}{0.0706, 0.0706, 0.0706}
\definecolor{GammaRed}{HTML}{B71325}
\definecolor{GammaGreen}{HTML}{004846}
\usepackage{booktabs}
\usepackage{lastpage}
\usepackage{graphicx}
\usepackage{enumitem}
\setlist{leftmargin=*,itemsep=0.4ex,parsep=0ex,topsep=0.8ex,partopsep=0ex}
\setlist[itemize]{label=\color{GammaRed}$\triangleright$}
\usepackage{sectsty}
\chapterfont{\normalfont\Large\color{GammaRed}}
\sectionfont{\normalfont\Large\color{GammaRed}}
\subsectionfont{\normalfont\large\color{GammaCharcoal}}
\subsubsectionfont{\normalfont\normalsize\color{GammaGreen}}

\usepackage{subfig}

\usepackage{caption}
\DeclareCaptionLabelFormat{abbrevfig}{\color{GammaRed}Fig.\ #2}
\DeclareCaptionLabelFormat{abbrevtab}{\color{GammaRed}Tab.\ #2}
\usepackage[pdftex]{hyperref}
\pdftrailerid{}
\hypersetup{colorlinks=true,linkcolor=GammaDarkGreen,citecolor=GammaDarkGreen,filecolor=GammaDarkGreen,urlcolor=GammaDarkGreen}

\addto\extrasenglish{%
}

\usepackage{geometry}
\usepackage[utf8]{inputenc}
\usepackage[T1]{fontenc}
\IfFileExists{nimbusmononarrow.sty}{\usepackage{nimbusmononarrow}}{}
\usepackage{tgheros}
\usepackage{sansmath}
\usepackage{fancyhdr}
\usepackage{titling}

\newcommand{\authorstyle}[1]{{\large\color{GammaCharcoal}#1}}
\newcommand{\institution}[1]{{\footnotesize\itshape\color{GammaDarkGreen}#1\/}}
\newcommand{\onbehalf}[1]{{\large\color{GammaCharcoal}#1}}

\pretitle{%
    \noindent
    \begin{minipage}[t]{0.63\textwidth}\vspace{20pt}
        \LARGE\color{GammaRed}
}

\posttitle{%
    \end{minipage}%
    \hfill
    \begin{minipage}[t]{0.33\textwidth}\vspace{-50pt}
        \raggedleft
        \includegraphics[width=\linewidth]{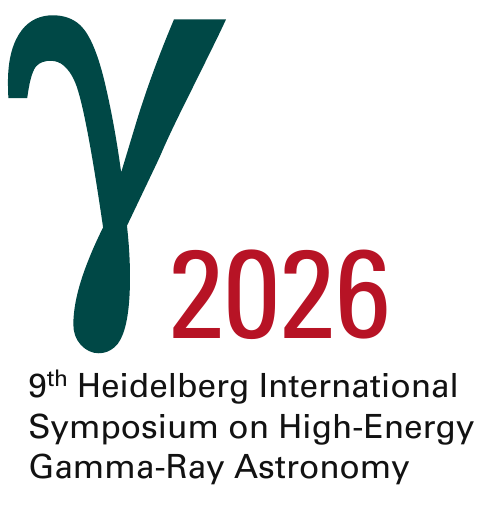}
    \end{minipage}%
}

\preauthor{\color{GammaDarkGreen}}
\postauthor{}
\predate{\begin{flushleft}\large\color{GammaRed}}
\postdate{\par\end{flushleft}}

\usepackage{lettrine}
\usepackage{xstring}
\newcommand{\initial}[1]{\lettrine[lines=2,findent=4pt,nindent=0pt]{\color{GammaRed}\emph{#1}}{}}
\newcommand{\lettrineabstract}[1]{\StrLeft{#1}{1}[\firstletter]\initial{\firstletter}\emph{{\StrGobbleLeft{#1}{1}}}}

\usepackage[backend=bibtex,style=numeric-comp,sorting=none,giveninits=true,citestyle=numeric]{biblatex}
\usepackage[autostyle=true]{csquotes}

\usepackage{lipsum}  

\title{
    A Deep Learning Approach to Improving the Arrival-Direction Accuracy of Gamma-Ray Air-Shower Measurements with a Ground-Based Detector
}
\author{
	\authorstyle{
M.\,Kobayashi\textcolor{GammaDarkGreen}{\textsuperscript{1}},
S.\,Okukawa\textcolor{GammaDarkGreen}{\textsuperscript{1}},
K.\,Hara\textcolor{GammaDarkGreen}{\textsuperscript{2}},
K.\,Hibino\textcolor{GammaDarkGreen}{\textsuperscript{3}},
Y.\,Katayose\textcolor{GammaDarkGreen}{\textsuperscript{4}},
K.\,Kawata\textcolor{GammaDarkGreen}{\textsuperscript{5}},
M.\,Ohnishi\textcolor{GammaDarkGreen}{\textsuperscript{5}},
T.\,K.\,Sako\textcolor{GammaDarkGreen}{\textsuperscript{6}},
T.\,Sako\textcolor{GammaDarkGreen}{\textsuperscript{5}},
A.\,Shiomi\textcolor{GammaDarkGreen}{\textsuperscript{2}} 
and M.\,Takita\textcolor{GammaDarkGreen}{\textsuperscript{5}}
    \onbehalf{for the Tibet\,AS$\gamma$ Collaboration}
    }
	\newline\newline
    {\footnotesize
        \textsuperscript{\color{GammaDarkGreen}1}\institution{Graduate School of Engineering Science, Yokohama National University}\\
        \textsuperscript{\color{GammaDarkGreen}2}\institution{College of Industrial Technology, Nihon University}\\
        \textsuperscript{\color{GammaDarkGreen}3}\institution{Faculty of Engineering, Kanagawa University}\\
        \textsuperscript{\color{GammaDarkGreen}4}\institution{Faculty of Engineering, Yokohama National University}\\
        \textsuperscript{\color{GammaDarkGreen}5}\institution{Institute for Cosmic Ray Research, University of Tokyo}\\
        \textsuperscript{\color{GammaDarkGreen}6}\institution{Department of Information and Electronics, Nagano Prefectural Institute of Technology}\\
    }
}
\date{\today}
\newcommand{\website}{\href{https://plan.events.mpg.de/event/543/}{Proceedings of the 9th Heidelberg Gamma-Ray Symposium}} 
\begin{document}
\sansmath
\maketitle
\thispagestyle{fancy}

\lettrineabstract{We present a deep learning approach to improving the arrival-direction reconstruction of gamma-ray air showers measured by the Tibet-III air-shower array. 
The particle density and relative hit timing recorded at each detector are encoded as an RGB image and analyzed using a CNN. 
The CNN output is combined with the conventional Cone-fit reconstruction in a final dense layer, achieving an improvement of $10$--$15\%$ in angular resolution compared to Cone-fit alone.
}

\section{Introduction}
The Tibet AS\,$\gamma$ experiment observes cosmic gamma rays using a ground-based air-shower array (Tibet-III)~\cite{Tibet_PRL2019}. 
In such ground-based detector arrays, accurately reconstructing the arrival direction of air showers is essential for analyses such as gamma-ray astronomy studies~\cite{Tibet_Nature2021,Tibet_PRL2021}. 
Tibet-III consists of approximately 600 detectors, and the conventional Cone-fit method achieves an angular resolution of approximately $0.2^\circ$--$0.5^\circ$ in the $10$--$100$\,TeV range~\cite{Tibet_PRL2019,Tibet2009,Tibet2010}, but there remains room for further improvement. 
The angular resolution obtained with this type of method is known to be approximately proportional to the inverse square root of the number of measured shower particles~\cite{NORIKURA1990,POIRIER1987,WCD_NAKADA}. 
However, increasing the number of detectors is not straightforward. 
In this work, we propose an arrival-direction reconstruction method based on deep learning. Simulated gamma-ray events are encoded as image-like data representing the particle density and hit timing at each detector, and are used to train a convolutional neural network (CNN). The CNN output is combined with the conventional Cone-fit reconstruction in a final dense layer.

\section{Tibet AS\,$\gamma$ Experiment}

The Tibet AS\,$\gamma$ experiment is located at Yangbajing on the Tibetan Plateau in China ($90.522^{\circ}$ east, $30.102^{\circ}$ north, 4,300\,m a.s.l., 
606 g/cm$^2$ atmospheric depth) and observes air showers induced by gamma rays and cosmic rays with energies greater than several teraelectron volts~\cite{Tibet_PRL2019,Tibet_PRL2021,Tibet_Nature2021}. 
The detector system comprises the surface air-shower array (Tibet-III), consisting of 597 scintillation detectors arranged in a grid over an area of 65,700\,m$^2$~\cite{Tibet_PRL2019}. 
Each Tibet-III detector consists of a plastic scintillator coupled to a PMT, with a lead plate placed above it to enhance sensitivity to secondary gamma-rays in a shower.
Each detector records the density and arrival time of secondary particles reaching it, and these data, collected across the array, are used to reconstruct the direction and scale of the shower.

\section{Air Shower Reconstruction and Well Reconstructed Event Selection}
In this work, we employed a conventional reconstruction method to determine air shower energy.
The pulse charge measured by each scintillation detector is converted into the particle number density $\rho$(particles/m$^2$). 
The total particle density, $\Sigma \rho$,  defined as the sum of the particle densities recorded by all detectors in an event, is
used to estimate an energy-sensitive shower size.
The $\Sigma\rho$ range from 100 to 10,000 was divided into 8 bins with logarithmic intervals.
To obtain an initial estimate of the shower arrival direction, we also employed a conventional method referred to as the Cone-fit method, in which a conical shower-front surface is fitted to the relative arrival times of particles detected across the array.


\par To use well-reconstructed air shower data for analysis,
we imposed the following conditions on data reconstructed using conventional methods.
\begin{itemize}[label=\textbullet]
    \item $10^2 < \Sigma\rho < 10^4$ (corresponding to approximately $11.5$--$738$~TeV)
    \item Cone-fit reconstructed zenith angle less than $40^\circ$
    \item Cone-fit residual error less than $1.0$~m
    \item At least 5 of the top 6 detectors by particle count located in the inner array region
\end{itemize}
We further propose a method, referred to as the Combined method, in which the Cone-fit reconstruction is corrected using a convolutional neural network (CNN) to improve accuracy. Each method is described in detail in the following subsections.
\subsection{Cone-fit Method}
\label{sec:conefit}
Several models have been proposed to describe the shower front for arrival-direction reconstruction~\cite{Tibet2009,Tibet2010,AUGER_JINST,LHAASO_ChinesePhysC,TA_ICRC2019,HAWC_APJ2024_2}. 
In this work, we employ the Cone-fit method, in which a conical shower-front surface is fitted to the relative arrival times of secondary particles detected across the array in order to determine the arrival direction of each air-shower event. 
This method assumes that the shower front propagates as a cone with a fixed opening angle~\cite{NORIKURA1990,WCD_NAKADA}. The reconstructed direction is obtained from the orientation of the fitted cone axis. This method achieves an angular resolution of approximately  $0.2^\circ$--$0.5^\circ$ in the $10$--$100$\,TeV range~\cite{Tibet_PRL2019,Tibet2009,Tibet2010}.

\subsection{Combined Method}
\begin{figure}
    \centering
    \includegraphics[width=\linewidth]{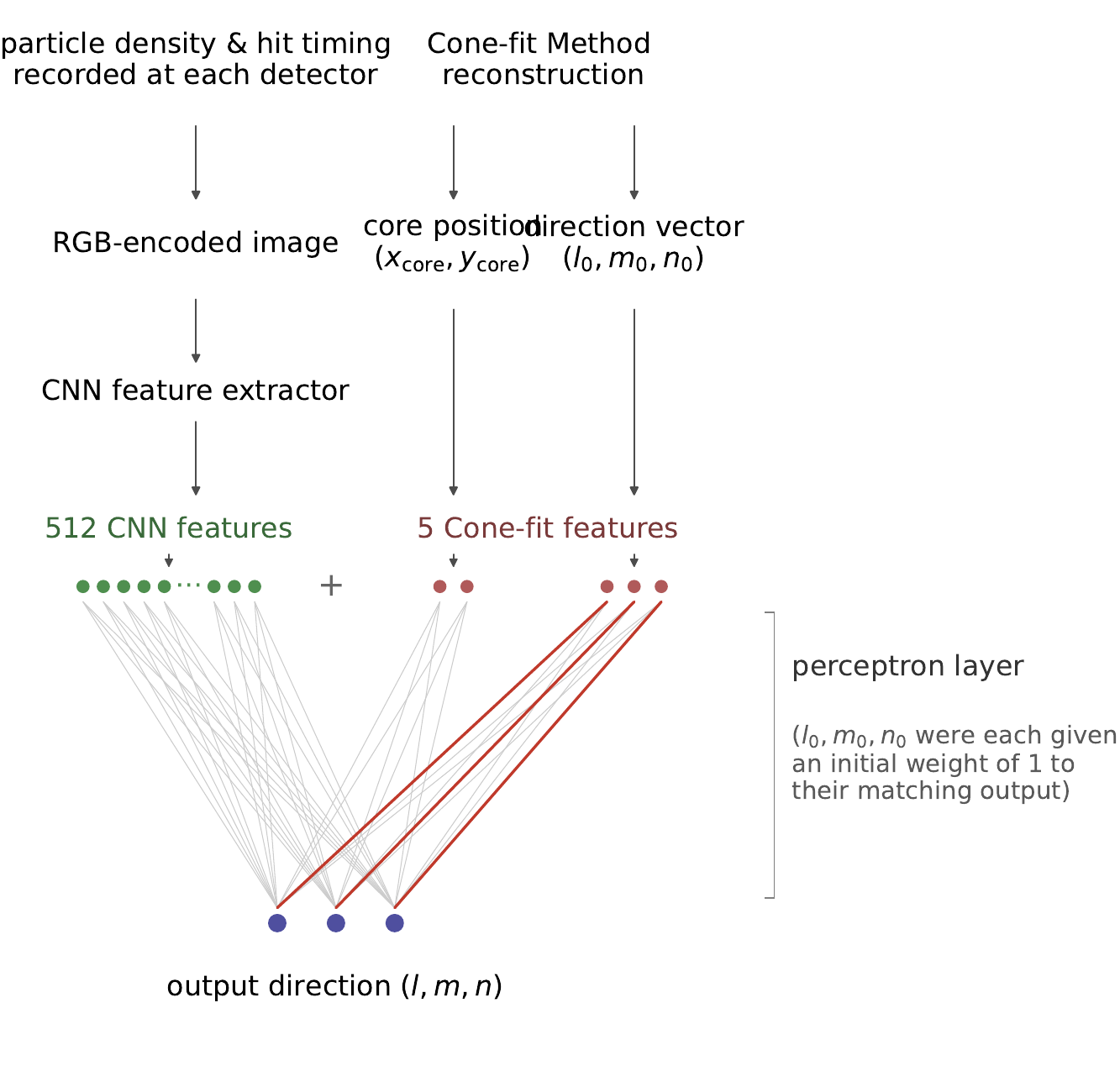}
    \caption{Schematic of the Combined method: features extracted by the CNN are concatenated with Cone-fit-derived global features and passed through a perceptron layer to produce the final direction vector.}
    \label{fig:network}
\end{figure}

The Cone-fit method described in Sec.~\ref{sec:conefit} determines the arrival direction by fitting a cone of fixed opening angle to the relative arrival times. 
In the Combined method, to further improve upon this result, we analyze the hit pattern of each event, i.e., the spatial distribution of the particle density and the relative hit timing, with a convolutional neural network (CNN). 
The features extracted by the CNN are combined with the reconstructed shower-core position and the direction vector obtained from Cone-fit, and passed through a perceptron layer to output the final direction vector. 
Figure~\ref{fig:network} shows the overall structure of the Combined method. 
As the CNN, we used EfficientNetB1~\cite{Tan2019EfficientNet}. 
In the following, we describe the CNN, the conversion of each event into an image, and the procedure to obtain the features from the image.
\subsubsection{CNN}
EfficientNet is a family of CNNs for image recognition, in which the depth, the width and the input resolution of the network are enlarged together at a fixed ratio~\cite{Tan2019EfficientNet}. 
The models are labeled B0--B7 in order of size, and the standard input of EfficientNetB1 is a three-channel image of $240\times240$ pixels; in this work, the input size is modified to $246\times246$ to match the upscaled array image.
We used EfficientNetB1 with the weights pre-trained on ImageNet as the initial values. 
The final layers for classification are not used, and only the part that extracts features from an image is employed. 
For the $246\times246$ three-channel input used here, this part outputs 1280 feature maps of $8\times8$ pixels.
\subsubsection{Image encoding}
\begin{figure}
    \centering
    \includegraphics[width=0.48\linewidth]{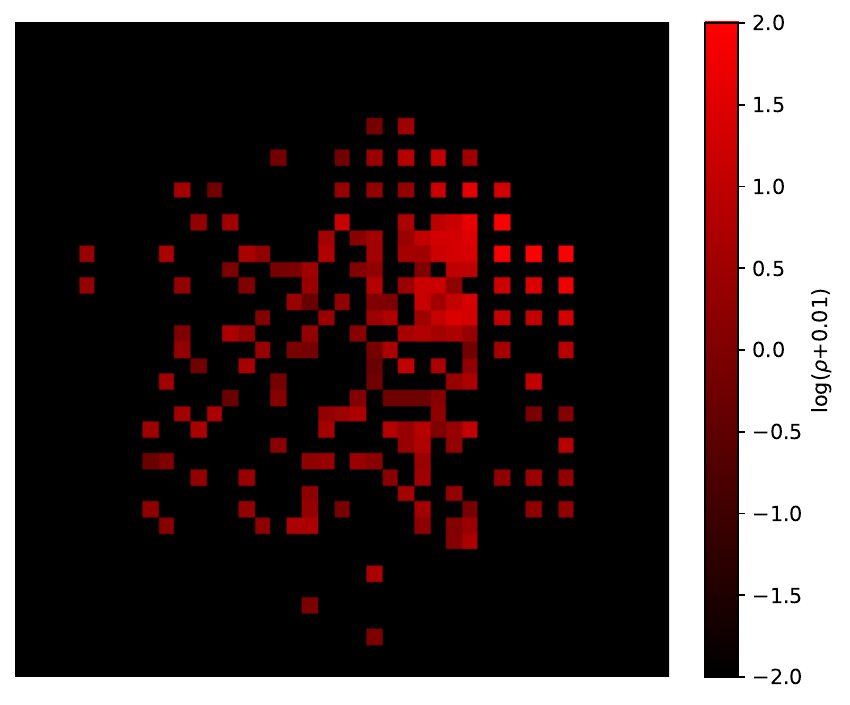}
    \includegraphics[width=0.48\linewidth]{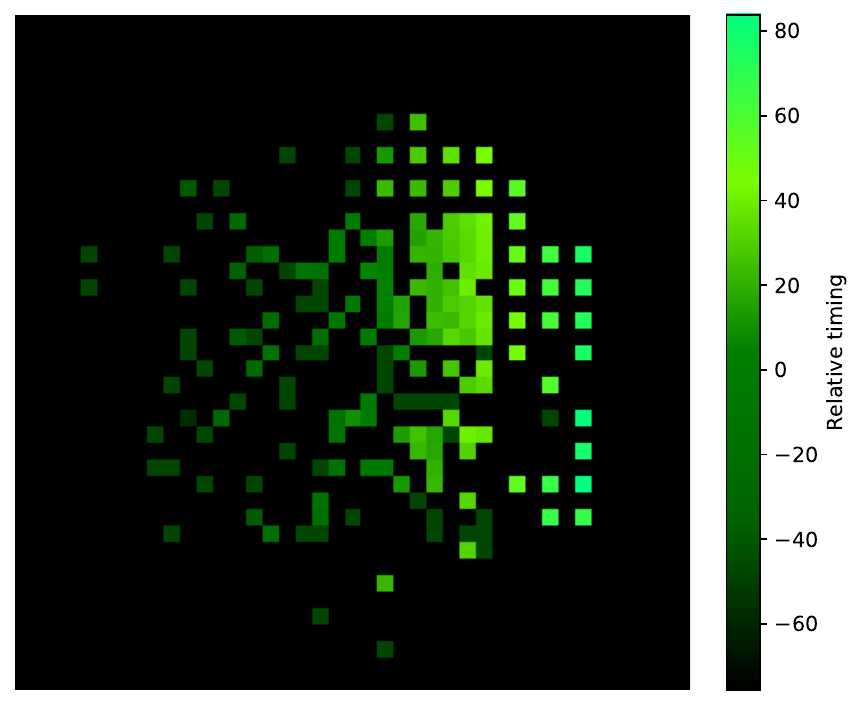}
    \caption{Example shower-image encoding. (a) Particle density. (b) Relative hit timing.}
    \label{fig:rgb}
\end{figure}

Since the input of the CNN is an image, each air-shower event is first encoded as an RGB image corresponding to the layout of the detector array. 
The R channel stores the particle density observed at each detector, the G channel stores the relative arrival time (hit timing), and the B channel is treated as an unused dummy channel.
Fig.~\ref{fig:rgb} shows an example of the re-visualization of this array data for a 98.6 TeV gamma-ray shower.
Fig.~\ref{fig:rgb}a shows a particle number density map, with the horizontal and vertical axes corresponding to array coordinates.
The color of each pixel represents the logarithm of the particle number density, $\log{(\rho+0.01)}$. 
Fig.~\ref{fig:rgb}b shows a relative hit timing map.
Using this image representation, spatial relationships between detectors, as well as information such as the spread and asymmetry of the shower, are expected to be naturally captured by the CNN as correlations between neighboring pixels. 
The $41\times41$ image, whose size is determined by the number of detectors in the array, is enlarged to $246\times246$ by repeating each pixel $6\times6$ times, to match the input size of the CNN.
\subsubsection{Feature extraction}
\begin{figure*}[t]
    \centering
    \includegraphics[width=0.8\linewidth]{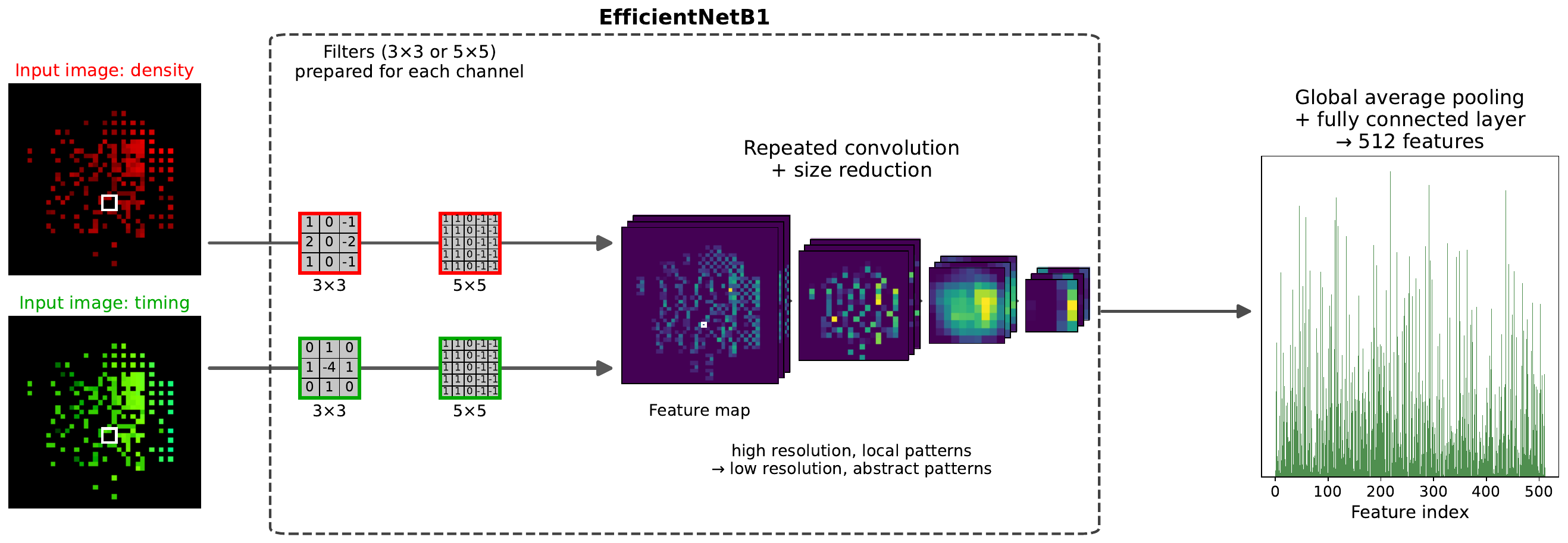}
    \caption{Schematic illustration of how the CNN obtains the 512 features from an input image. The input has two channels, the density (red) and the timing (green). The dashed box indicates the part of the network corresponding to EfficientNetB1. A filter prepared for each channel is moved over the image, and the outputs are summed to form a feature map. This operation is repeated while the image size is reduced, and the final feature maps are converted into the 512 features by global average pooling and a fully connected layer. The filter values, the image sizes and the intermediate images are examples for illustration and are not those of the trained network.}
    \label{fig:cnn_flow}
\end{figure*}

\begin{figure*}[t]
    \centering
    \includegraphics[width=0.9\linewidth]{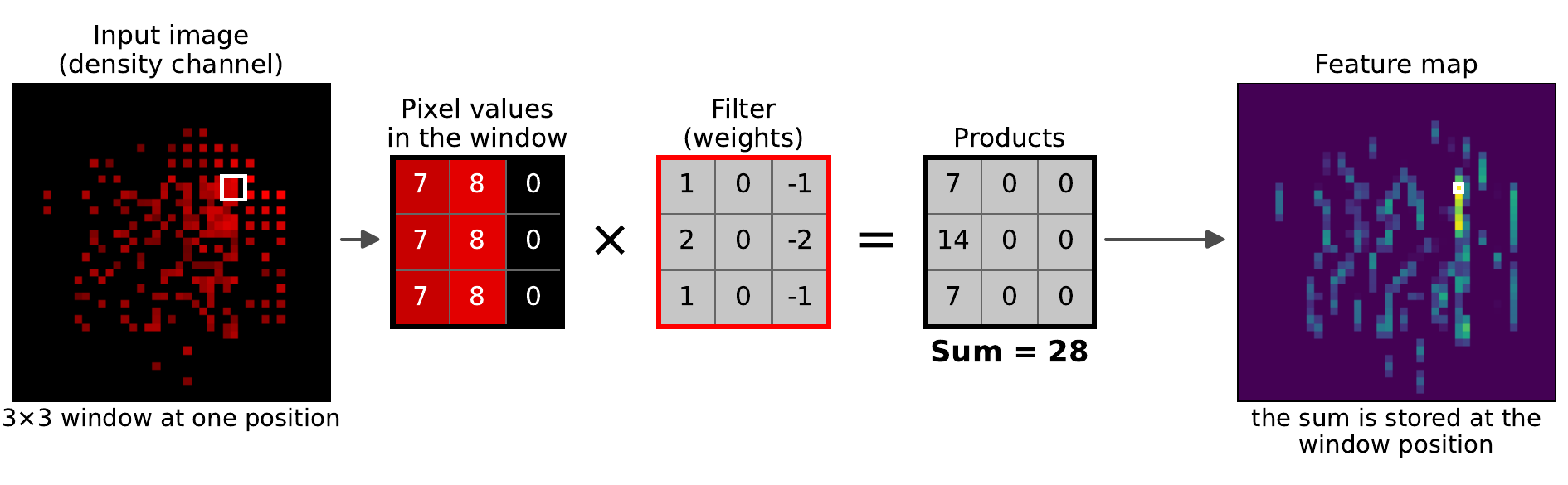}
    \caption{Illustration of the convolution operation. The pixel values in a $3\times3$ window of the input image (density channel) are multiplied by the corresponding filter weights, and the sum of the products is stored in the feature map at the window position. The window is moved over the whole image and the same operation is repeated at every position. The timing channel is processed in the same way with its own filter, and the results of the two channels are summed. The pixel values and the filter weights are examples for illustration.}
    \label{fig:conv}
\end{figure*}

Fig.~\ref{fig:cnn_flow} illustrates how the CNN obtains the features from the image. 
In the convolution layers, filters of small size ($3\times3$ or $5\times5$ pixels) are moved over the image, and at each position, the sum of the pixel values weighted by the filter values is calculated, as illustrated in Fig.~\ref{fig:conv}. 
Separate filters are applied to the density and timing channels, and their outputs are combined to create a single feature map. 
By repeating the convolution together with pooling, which reduces the image size, local patterns such as the density gradient are extracted in the early layers, and more abstract patterns made from them are extracted in the deeper layers. 
For the $246\times246$ input, the final feature maps consist of 1280 maps of $8\times8$ pixels. Each map is averaged over the image by global average pooling, giving 1280 values, which are converted into the 512-dimensional feature vector by a fully connected layer.
These features are combined with the reconstructed shower-core position $(x_{\rm core}, y_{\rm core})$ 
and the direction vector $(l_0, m_0, n_0)$ obtained from Cone-fit (fixed after reconstruction), 
forming a total of 517-dimensional features, which are input to a perceptron layer to output the final direction vector $(l, m, n)$. 
Dropout regularization is applied to the 512 features.
\subsubsection{Training}
For weight initialization, the weights connecting the 512 CNN-derived features to the core positions $(x_{\rm core},y_{\rm core})$ were initialized using a truncated normal distribution with zero mean and a standard deviation $\sigma$ drawn uniformly at random from the range $10^{-4} \leq \sigma \leq 10^{-3}$.
In contrast, the weights of the connections between $l_0$ and $l$, $m_0$ and $m$, and $n_0$ and $n$ were initialized to 1. This initialization allows the network to use the Cone-fit reconstruction as a reference while learning to improve the arrival-direction accuracy by utilizing the features extracted from the CNN.
The network is trained to minimize the mean squared error between the output and the true direction vector, using the Nadam optimizer with an initial learning rate of $10^{-4}$ and a batch size of 8. 
The learning rate is halved when the validation loss does not improve for three epochs, and the model with the smallest validation loss is adopted. 
The simulated gamma-ray events are divided into training and validation samples at a ratio of about 9:1, and the training is performed separately for each $\Sigma\rho$ bin.

\section{Generation of Simulation Data}
To develop the analysis method and evaluate it, we used data from Monte Carlo simulations. 
Gamma-ray-induced air showers were generated using CORSIKA7.6400~\cite{CORSIKA}, followed by a detector simulation that models the response of each Tibet-III detector using GEANT4 10.02~\cite{Tibet_KURASHIGE}. 
When generating training data, we ensured that events are evenly distributed across the entire energy range so that sufficient data are available even in the high-energy region; to this end,
we adopted a relatively flat gamma-ray spectrum and set the primary-particle spectrum at $dN/dE \propto E^{-2}$ over the energy range from 300\,GeV to 10\,PeV.
Furthermore, the arrival directions of the training events were distributed isotropically over zenith angles below $60^\circ$, instead of following the Crab Nebula orbit as in the test set.
The zenith angle was restricted to less than $60^\circ$, the observation altitude was set to 4300\,m, and the shower core position was restricted to within 300 m of the center of the Tibet-III array. 
These conditions apply to both datasets. 
The total number of primaries is approximately $1.0\times10^{8}$ events for the training data set and approximately $6.9\times10^{8}$ events for the test data set. 
\begin{table*}
    \centering
    \begin{tabular}{|l|c|c|}
        \hline
        \rowcolor{lightgray}
        \textbf{Purpose} & \textbf{Training} & \textbf{Test} \\
        \hline \hline
        Primaries & \multicolumn{2}{c|}{Gamma-rays} \\
        \hline
        Energy region & \multicolumn{2}{c|}{$300$~GeV -- $10$~PeV} \\
        \hline
        Energy spectrum of primaries & $dN/dE \propto E^{-2}$ & $dN/dE \propto E^{-2.6}$ \\
        \hline
        Arrival direction of primaries & All directions, isotropic & Crab Nebula orbit \\
        \hline
        Zenith angle & \multicolumn{2}{c|}{$< 60^\circ$} \\
        \hline
        Observation altitude & \multicolumn{2}{c|}{$4300$~m} \\
        \hline
        Core position of air shower & \multicolumn{2}{c|}{$< 300$~m from the center of Tibet-III} \\
        \hline
        Total number of primaries & $\sim 1.0\times10^{8}$ events & $\sim 6.9\times10^{8}$ events \\
        \hline
    \end{tabular}
    \caption{Simulation conditions for the datasets.}
    \label{tab:sim}
\end{table*}
\section{Analysis and Results}
\subsection{Improvement in Directional Resolution}
\begin{figure}
    \centering
    \includegraphics[width=0.8\linewidth]{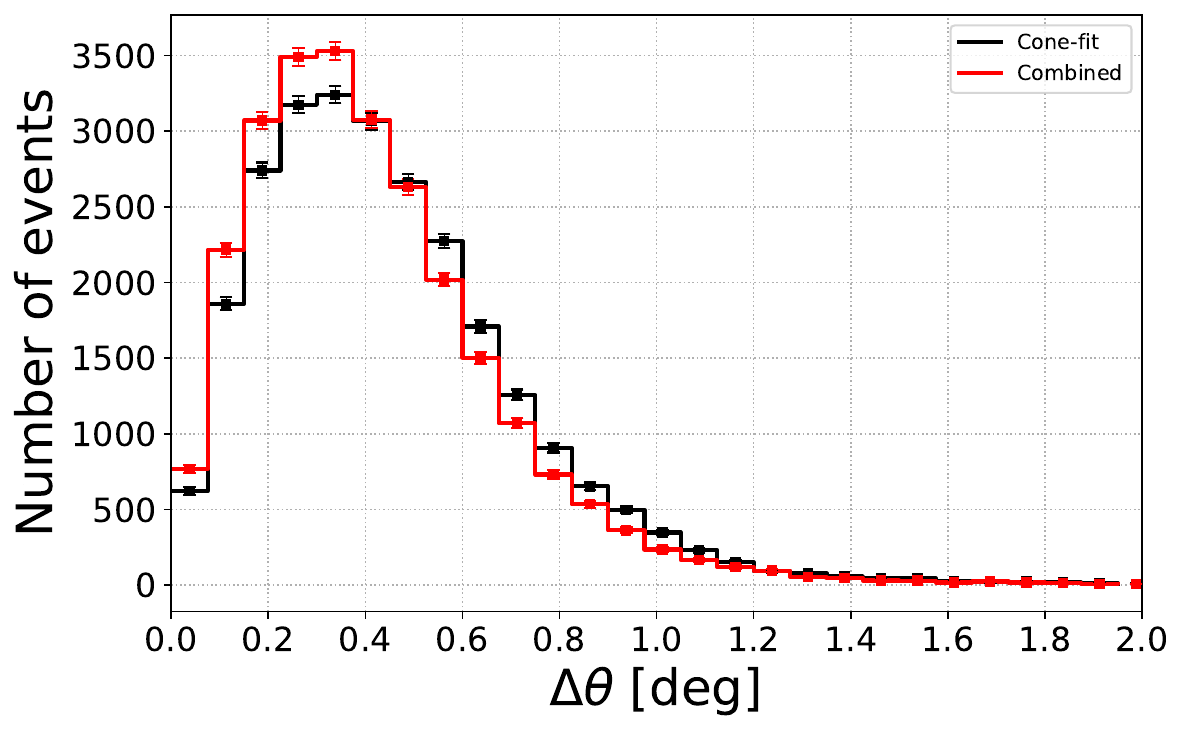}
    \\[4pt]
    \includegraphics[width=0.8\linewidth]{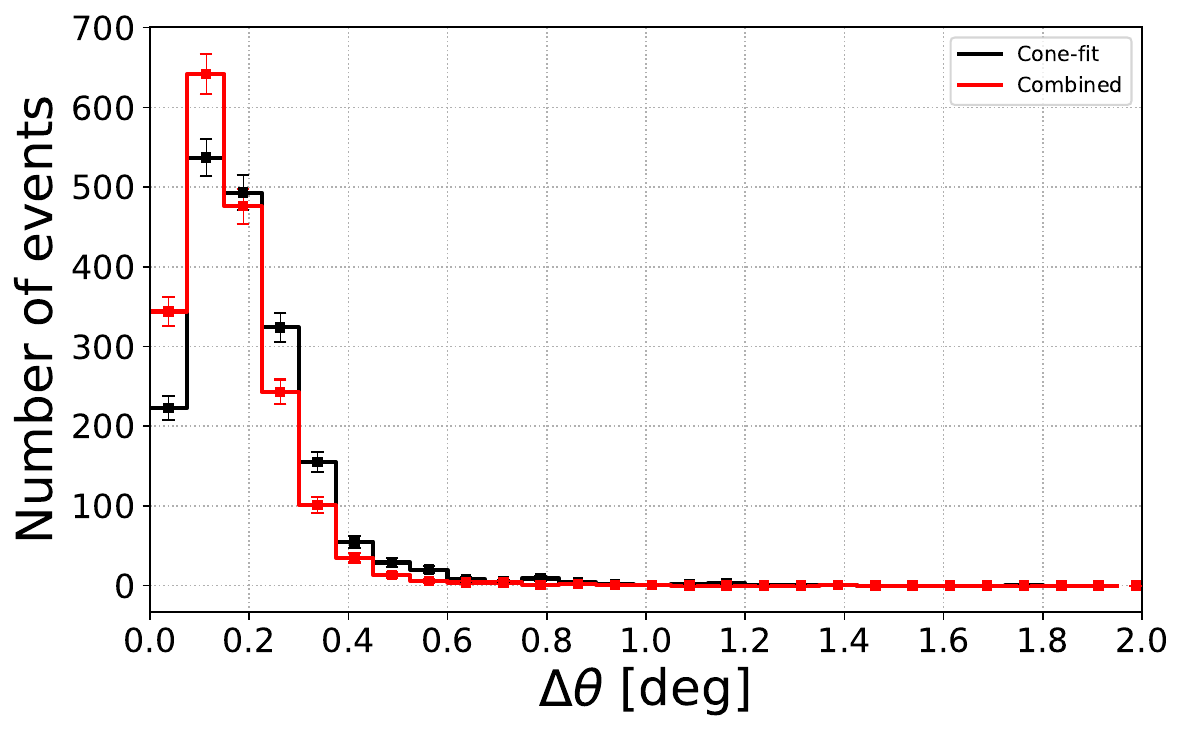}
    \caption{Histograms of $\Delta\theta$ for two representative $\Sigma\rho$ bins: $178 \leq \Sigma\rho < 316$ (top) and $1778 \leq \Sigma\rho < 3162$ (bottom).}
    \label{fig:dtheta_hist}
\end{figure}

We evaluated the angular difference $\Delta\theta=|\theta_{\rm rec}-\theta_{\rm true}|$ between the reconstructed direction $\theta_{\rm rec}$ and the true arrival direction $\theta_{\rm true}$ (i.e., the angle between them) for both the Cone-fit and the Combined methods, denoted by $\Delta\theta_{\rm Cone\text{-}fit}$ and $\Delta\theta_{\rm Combined}$, respectively.
The data were divided into eight $\Sigma\rho$ bins, and the angular resolution was defined as the median of the $\Delta\theta$ distribution in each bin.
Figure~\ref{fig:dtheta_hist} shows the $\Delta\theta$ histograms for $178 \leq \Sigma\rho < 316$ and $1778 \leq \Sigma\rho < 3162$.
The distribution for the Combined method is shifted toward smaller $\Delta\theta$, and the angular resolution is improved by approximately $10$--$15\%$ over the entire $\Sigma\rho$ range evaluated.

\begin{figure}[!t]
    \centering
    \includegraphics[width=0.49\linewidth,height=0.49\linewidth,keepaspectratio]{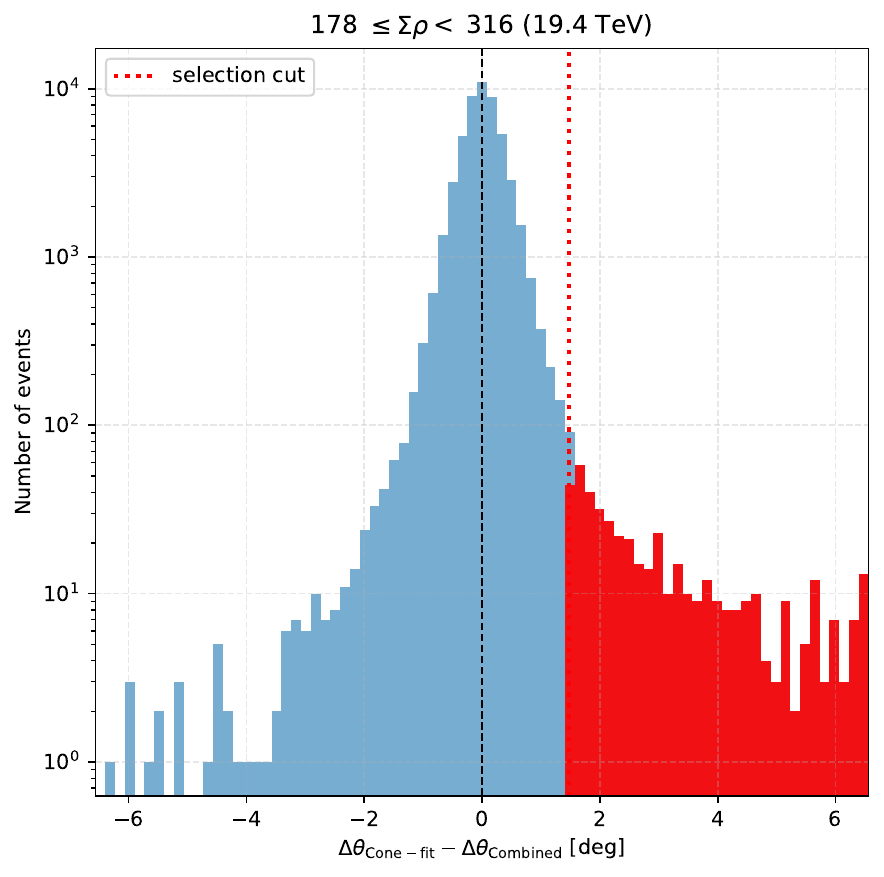}\hfill
    \includegraphics[width=0.49\linewidth,height=0.49\linewidth,keepaspectratio]{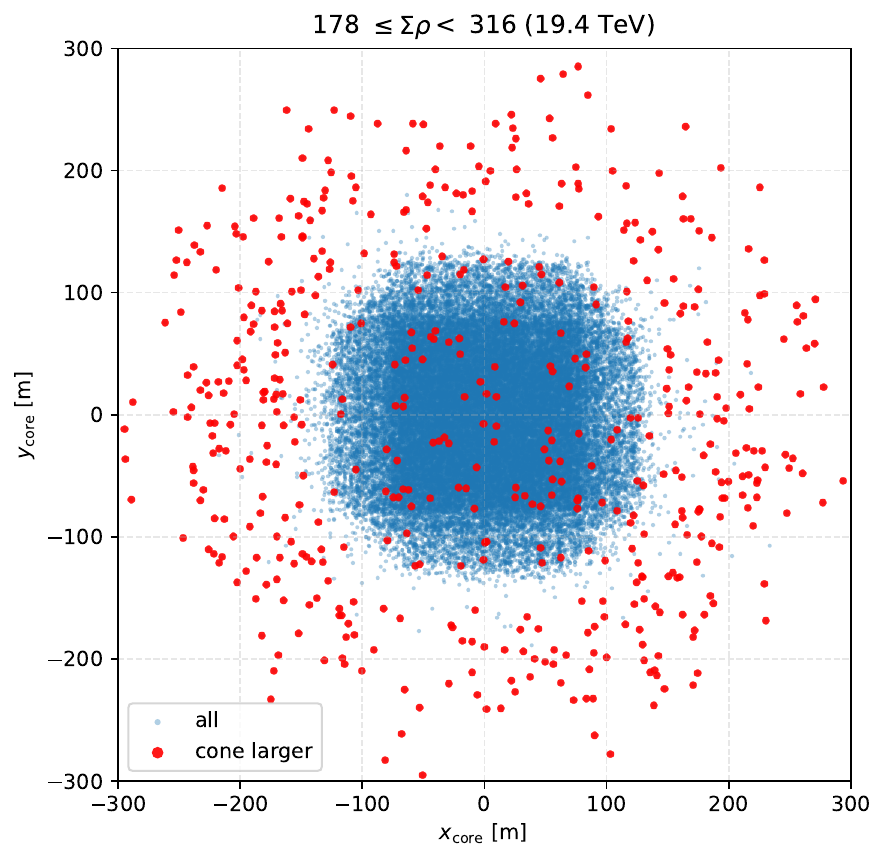}\\[2pt]
    \includegraphics[width=0.49\linewidth,height=0.49\linewidth,keepaspectratio]{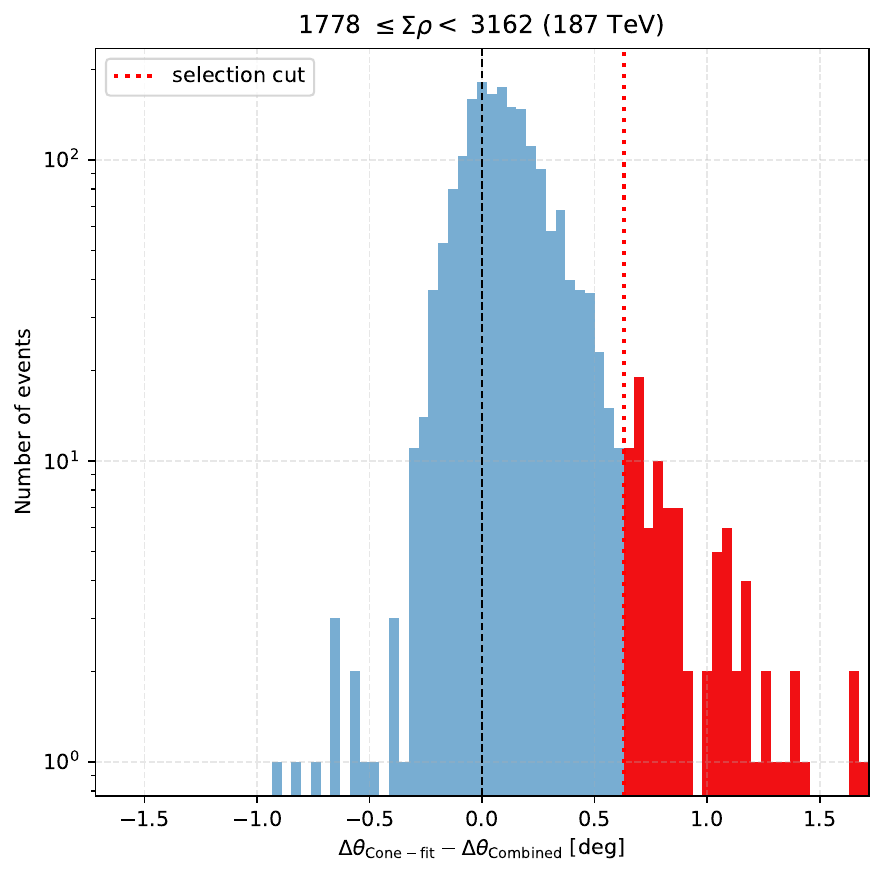}\hfill
    \includegraphics[width=0.49\linewidth,height=0.49\linewidth,keepaspectratio]{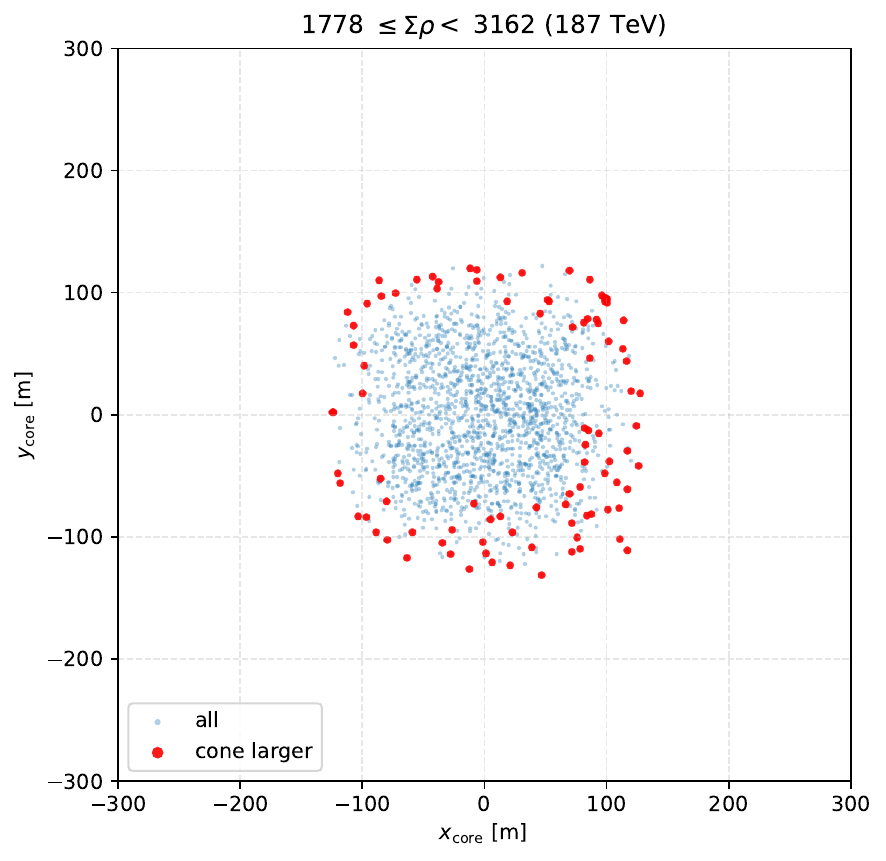}
    \caption{Top: $178 \leq \Sigma\rho < 316$. Bottom: $1778 \leq \Sigma\rho < 3162$. Left: distributions of $\Delta\theta_{\rm Cone\text{-}fit}-\Delta\theta_{\rm Combined}$; events to the right of the dotted line are cone-larger events (red). Right: core positions of all events (blue) and cone-larger events (red). The selected fraction is larger for the higher-$\Sigma\rho$ bin.}
    \label{fig:core}
\end{figure}

To investigate which events benefit most from the Combined method, we examined, for each $\Sigma\rho$ bin, the events with the largest values of $\Delta\theta_{\rm Cone\text{-}fit}-\Delta\theta_{\rm Combined}$ (hereafter ``cone-larger events''). The selected fraction was chosen for each bin so that a sufficient number of events is shown.
Figure~\ref{fig:core} shows the distribution of this quantity with the selection cut (left) and the reconstructed core positions of all events and of the cone-larger events (right) for $178 \leq \Sigma\rho < 316$ (top) and $1778 \leq \Sigma\rho < 3162$ (bottom).
In both bins, the cone-larger events are found preferentially far from the array center, i.e., near or outside the edge of the array.
This tendency was observed in all the $\Sigma\rho$ bins we examined, indicating that the Combined method is effective for events with cores far from the array center, regardless of $\Sigma\rho$ (a proxy for the primary energy).

\subsection{Feature Importance}
The importance of an input feature $k$ for output component $j$ is defined as $\|w_k^{(j)}\|_2$, the L2 norm of the perceptron weights connecting that feature to the output.
The CNN entry in each panel corresponds to the sum of the importances of the 512-dimensional CNN features.
For both components, the corresponding Cone-fit-derived input ($m_0$ for $m$, $n_0$ for $n$) shows the highest importance.
This is expected because the weight connecting this input to the output was initialized to one, and it indicates that the perceptron continues to rely on the Cone-fit-derived estimate as the primary cue after training.
In contrast, no single CNN-derived feature stands out; their importances are distributed over the 512 dimensions.
This suggests that the CNN-derived features contribute to the correction collectively rather than through a small number of specific features, and that the model refines the Cone-fit-derived estimate.

\begin{figure}
    \centering
    \includegraphics[width=0.48\linewidth]{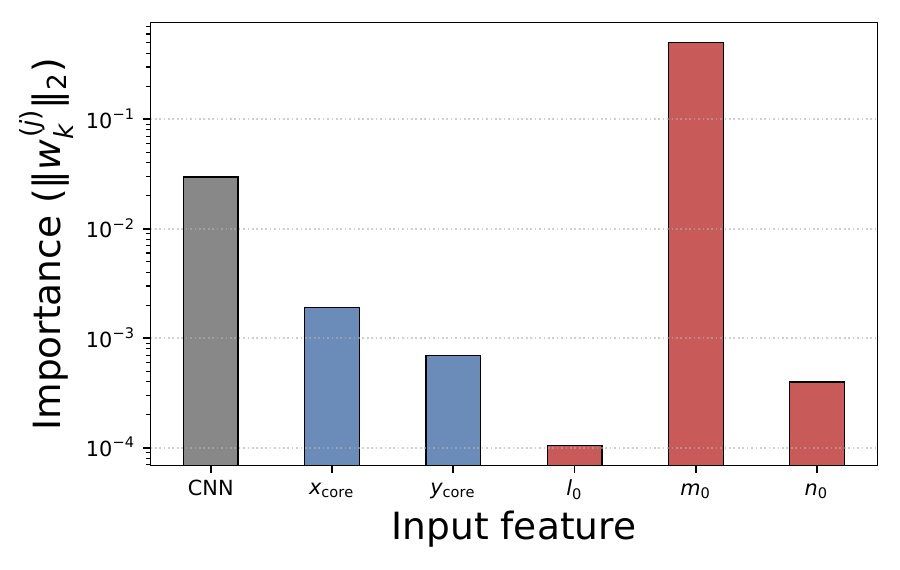}
    \includegraphics[width=0.48\linewidth]{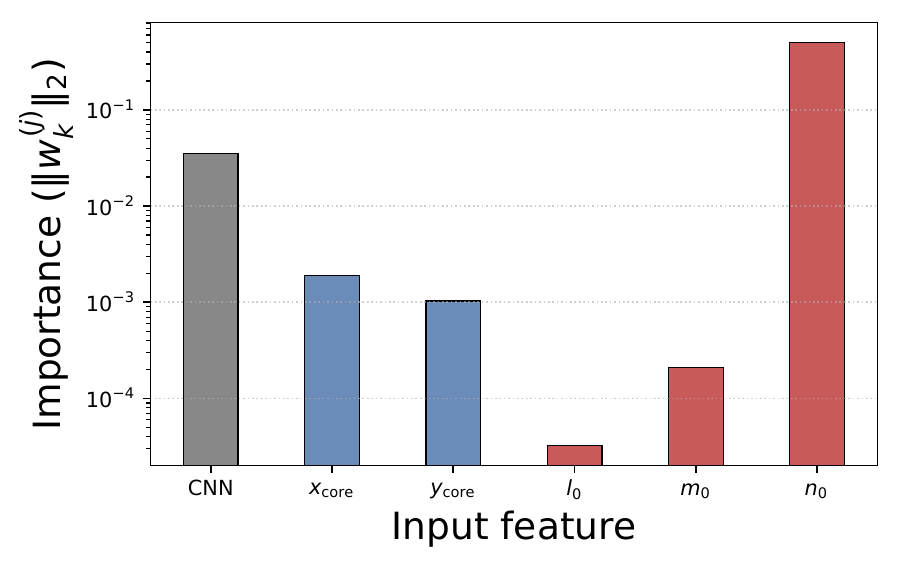}
    \caption{Feature importance for the output components $m$ (left) and $n$ (right).}
    \label{fig:featimp}
\end{figure}
%
%
\section{Conclusion}
In this work, we proposed a deep learning-based method (Combined method) to improve the accuracy of gamma-ray arrival-direction reconstruction in the Tibet-III air-shower array. 
Each air-shower event is encoded as an RGB image representing the particle density and relative hit timing, and features extracted by a CNN are combined with the conventional Cone-fit reconstruction to estimate the final arrival direction. 
The Combined method achieves an angular resolution superior to that of Cone-fit alone across the entire evaluated $\Sigma\rho$ range, corresponding to approximately $10$--$700$\,TeV, with an improvement of approximately $10$--$15\%$, 
roughly equivalent to increasing the 597-detector Tibet-III array by $150$--$200$ detectors. 
The events that benefit most from the Combined method were found preferentially at large distances from the array center, regardless of $\Sigma\rho$. 
The feature-importance analysis suggests that the model refines its prediction starting from the Cone-fit-derived estimate, drawing on the full set of CNN-derived features rather than depending on any single input. 
Extending the CNN to a multi-task framework for simultaneous energy and direction estimation is a promising avenue for future work.
%
%
\section*{Acknowledgements}
This work is supported by the joint research program of the Institute for Cosmic Ray Research (ICRR), the University of Tokyo.
\printbibliography[title={References}]
%
%
%
%
\end{document}